\documentclass[twocolumn]{aastex631}
\AddToHook{shipout/before}{
    \pdfpagewidth=21cm
    \pdfpageheight=29.7cm
}

\usepackage{CJK}
\usepackage[T1]{fontenc}

\usepackage[utopia]{mathdesign}

\usepackage{mathtools}
\usepackage{xcolor}
\definecolor{dblue}{RGB}{30,144,255}

\shorttitle{\it---\,Maximum Mass of Spherical Neutron Stars\,---}
\shortauthors{---\,Shi $\&$ Cai $\&$ Ma\,---}

\graphicspath{{./}{figures/}}

\usepackage{mathrsfs}
\usepackage{amssymb}
\usepackage{amsmath}
\usepackage{graphicx}
\usepackage[normalem]{ulem}
\usepackage{bm}
\usepackage{longtable}
\usepackage{slashed}
\renewcommand\theequation{\arabic{equation}}

\usepackage{hyperref}
\hypersetup{colorlinks,linkcolor={teal},citecolor={magenta},urlcolor={teal}}

\renewcommand\sout{\bgroup \color{red} \ULdepth=-.5ex \ULset}

\renewcommand{\v}[1]{\textbf{#1}}
\renewcommand{\rm}[1]{\textrm{#1}}
\renewcommand{\d}{\mathrm{d}}

\renewcommand{\baselinestretch}{.91}

\makeatletter
\let\frontmatter@title@above=\relax
\makeatother

\renewcommand\thesection{\arabic{section}}

\let\oldbibliography\thebibliography
\renewcommand{\thebibliography}[1]{
  \oldbibliography{#1}
  \setlength{\itemsep}{1pt}
  \setlength{\baselineskip}{10.pt}
  \setlength{\lineskiplimit}{-\maxdimen}
}

\usepackage{tikz}

\definecolor{lime}{HTML}{A6CE39}
\DeclareRobustCommand{\orcidicon}{
	\begin{tikzpicture}
	\draw[lime, fill=lime] (0,0) 
	circle [radius=0.16] 
	node[white] {{\fontfamily{qag}\selectfont \tiny ID}};
	\draw[white, fill=white] (-0.0625,0.095) 
	circle [radius=0.007];
	\end{tikzpicture}
	\hspace{-2mm}
}
\foreach \x in {A, ..., Z}{%
	\expandafter\xdef\csname orcid\x\endcsname{\noexpand\href{https://orcid.org/\csname orcidauthor\x\endcsname}{\noexpand\orcidicon}}
}

\makeatletter
\def\sec@upcase#1{#1}
\makeatother

\makeatletter
\@two@col@apptrue
\makeatother

\AtBeginDocument{
    \flushbottom
    \setlength{\parskip}{0pt plus 3pt}
    \setlength{\abovedisplayskip}{10pt plus 6pt minus 3pt}
    \setlength{\belowdisplayskip}{10pt plus 6pt minus 3pt}
    \setlength{\abovedisplayshortskip}{0pt plus 5pt}
    \setlength{\belowdisplayshortskip}{6pt plus 5pt minus 3pt}
    \setlength{\textfloatsep}{12pt plus 8pt minus 4pt}
    \setlength{\floatsep}{12pt plus 6pt minus 4pt}
    \setlength{\intextsep}{12pt plus 6pt minus 4pt}
}

\AddToHook{selectfont}{%
  \fontdimen2\font=1.55pt\relax
}

\usepackage{etoolbox}

\makeatletter
\patchcmd{\frontmatter@abstract}
    {\hsize = 478pt}
    {\hsize = \textwidth \advance\hsize by -34pt}
    {}{\PackageWarning{abstract}{Patch failed}}
\let\abstract\frontmatter@abstract
\makeatother

\usepackage{xurl}
\begin{document}

\begin{CJK*}{UTF8}{gbsn}

\title{\large Emergence and Extraction of the Maximum Mass of Spherical Neutron Stars}

\author{Jian-Hao Shi\orcidD{}}
\affiliation{Department of Physics and Center for Field Theory and Particle Physics, Fudan University, Shanghai 200438, China}
\affiliation{Shanghai Research Center for Theoretical Nuclear Physics, NSFC and Fudan University, Shanghai 200438, China}

\author{Bao-Jun Cai\orcidA{}}
\affiliation{Shanghai Research Center for Theoretical Nuclear Physics, NSFC and Fudan University, Shanghai 200438, China}
\affiliation{Key Laboratory of Nuclear Physics and Ion-beam Application (MOE), Institute of Modern Physics, Fudan University, Shanghai 200433, China}

\author{Yu-Gang Ma\orcidC{}}
\affiliation{College of Physics, East China Normal University, Shanghai 200241, China}
\affiliation{Shanghai Research Center for Theoretical Nuclear Physics, NSFC and Fudan University, Shanghai 200438, China}
\affiliation{Key Laboratory of Nuclear Physics and Ion-beam Application (MOE), Institute of Modern Physics, Fudan University, Shanghai 200433, China}

\email{bjcai@fudan.edu.cn; mayugang@fudan.edu.cn}

\date{\today}

\renewcommand{\abstractname}{\small ABSTRACT}
\begin{abstract}
\small

Individual neutron star (NS) masses can be measured
astronomically, whereas the maximum mass of
spherical NSs, known as the Tolman--Oppenheimer--Volkoff
(TOV) mass $M_{\rm{TOV}}$, is in essence a theoretical limit.
Can this limit be inferred from stars that have not yet reached it?
Across diverse equations of state (EOSs), we uncover a nearly
linear decrease in the mass log-stability slope with
NS mass over a broad range.
Combining this scaling with an effective causality boundary
in the NS mass-radius plane, rooted in the intrinsic structure
of the TOV equations, and extrapolating to the stability
limit yields $M_{\rm{TOV}}\approx2.14^{+0.06}_{-0.05}\,M_\odot$,
with the central estimates differing by less than 1\%
between the EOS classes. Our findings reveal an intimate connection between causality,
stellar stability, and the intrinsic bounds governing
relativistic stars, opening new routes to understanding how
fundamental physical limits emerge in supradense matter.\\
\end{abstract}

\section*{\small\bfseries 1. Introduction: How Does the Maximum Mass of \\Stable Neutron Stars Emerge?}

The mass of an individual neutron star (NS) is an observable.
The maximum mass attainable by cold, stable and spherical NSs,
known as the Tolman--Oppenheimer--Volkoff (TOV)
\,\citep{Tolman1939,OV1939} mass $M_{\rm{TOV}}$,
is by its very nature a theoretical limit.
{Observations tell us how massive NSs are, but not necessarily
how massive they can be.}
Ideally, $M_{\rm{TOV}}$ should emerge from the underlying physics,
with astronomical observations serving to constrain, support,
or disfavor the theoretical prediction.
Central to this endeavor is our understanding of the equation
of state (EOS) of dense matter around and above nuclear saturation density,
built upon decades of research in nuclear theory,
nuclear structure, and heavy-ion collisions
\,\citep{Huth2022,Sorensen2023,Li26PRL,Ma26NST},
and enriched by increasingly precise constraints
from gravitational-wave (GW) observations\,\citep{Abbott2018}
and X-ray pulse profile modeling with the Neutron Star
Interior Composition Explorer (NICER) mission\,\citep{Lattimer2021,Chatziioannou2025RMP,Li25SCPMA}.

In their seminal work, \citet{Rhoades1974} showed that
a meaningful upper bound on $M_{\rm{TOV}}$ could be
established even in the absence of precise knowledge
of the supranuclear EOS.
Their construction invoked microscopic stability and causality,
$0\leq s^2\equiv{\rm{d}}P/{\rm{d}}\varepsilon\leq 1$
($s$, $P$, and $\varepsilon$ being the sound speed, pressure,
and energy density, respectively; $c=G=1$ unless noted), together with an idealized maximally stiff linear EOS 
above a prescribed density.
While the former are fundamental physical requirements,
nature need not realize the latter.
Subsequent investigations by \citet{Hartle1978} and
\citet{Kalogera1996} further developed this reasoning,
with the resulting bounds depending on the fiducial
density up to which the EOS is assumed to be reliable.
The advent of multi-messenger astronomy has since led to
substantial progress in constraining $M_{\rm{TOV}}$
\,\citep{Mar2017,Shibata17PRD,Rezzolla2018,Ruiz2018,
Golomb25PRD,Chen26ApJ}.
Causality constrains not only the microscopic EOS
but also the macroscopic structure of relativistic stars.
This opens a new route to the maximum mass:
How tightly can $M_{\rm{TOV}}$ be constrained by the
mass-radius (M-R) relation of less massive NSs and its causal boundaries?

{A physical limit may be difficult to probe directly, yet its
presence can be felt well before it is reached.}
Central to our approach is the mass log-stability slope,
$\Psi\equiv 2{\rm{d}}\ln M_{\rm{NS}}/{\rm{d}}\ln\varepsilon_{\rm{c}}$
\,\citep{Cai26PRDTA},
which characterizes the response of the stellar mass $M_{\rm{NS}}$
to changes in the central energy density $\varepsilon_{\rm{c}}$
and vanishes at the stability limit: $\Psi(M_{\rm{TOV}})=0$.
Its behavior over the mass interval $1.2$-$2.0\,M_{\odot}$,
where stellar radii are better constrained observationally,
provides a basis for extrapolating $\Psi$ toward its vanishing point.
Combining the fundamental condition $\Psi=0$ with an effective
causality boundary in the NS M-R plane established
within the intrinsic perturbative analysis of the dimensionless
TOV (IPAD-TOV) equations\,\citep{Cai23ApJ,Cai23PRD},
we obtain a theoretical estimate of
$M_{\rm{TOV}}\approx 2.14\,M_{\odot}$
with relatively weak EOS-model dependence.
Our findings suggest that the maximum mass of NSs can be
understood, to a considerable extent, through the interplay
between stellar structure at lower masses and the constraints
imposed by causality on strongly interacting matter under
intense gravity.

\section*{\small\bfseries 2. Effective Causality Boundaries 
in the NS M-R Plane: Theory Meets Observations}

Causality is a basic microscopic requirement\,\citep{Landau1987},
but its consequences extend to the macroscopic structure of
relativistic stars. 
One particularly useful manifestation of causality is
a lower bound on the NS radius at a given mass,
which can be expressed as
\begin{equation}
R\geq R_{\min}(M_{\rm{NS}}).
\label{eq_Rmin}
\end{equation}
Neither the Schwarzschild boundary associated with black holes
nor the Buchdahl boundary, which is approached in the limiting
configuration of a uniform-density relativistic fluid
sphere\,\citep{Buchdahl1959}, invokes microscopic causality.
Within the IPAD-TOV framework\,\citep{Cai23ApJ,Cai23PRD},
the causality condition $s^2\leq1$, together with the
intrinsic structure of the TOV equations, leads to an effective
upper limit of approximately 0.38 on the central EOS-parameter
$\rm{X}\equiv P_{\rm{c}}/\varepsilon_{\rm{c}}$ at the
maximum-mass configuration\,\citep{Cai23ApJ},
considerably below the conventional causal upper limit of
unity from Special Relativity.
Through the characteristic mass and radius scalings emerging
from the TOV equations, this microscopic constraint manifests
itself macroscopically as an effective causality boundary
in the NS M-R plane\,\citep{Cai23PRD},
\begin{equation}
{R}/{\rm{km}}\gtrsim
4.73{M_{\rm{NS}}}/{M_\odot}+1.14.
\label{eq_IPAD_boundary}
\end{equation}
While the functional forms of the underlying scalings originate
from the TOV equations themselves, their coefficients are
calibrated against several hundred realistic
EOSs\,\citep{Cai23ApJ,Cai23PRD}.
Relation (\ref{eq_IPAD_boundary}) is therefore neither a purely
analytical prediction nor an empirical fit to astronomical
observations; it incorporates both the intrinsic structure of
relativistic stellar equilibrium and our accumulated knowledge
of dense matter.

\renewcommand{\figurename}{FIG.}
\begin{figure}[h!]
\centering
\includegraphics[width=\columnwidth]{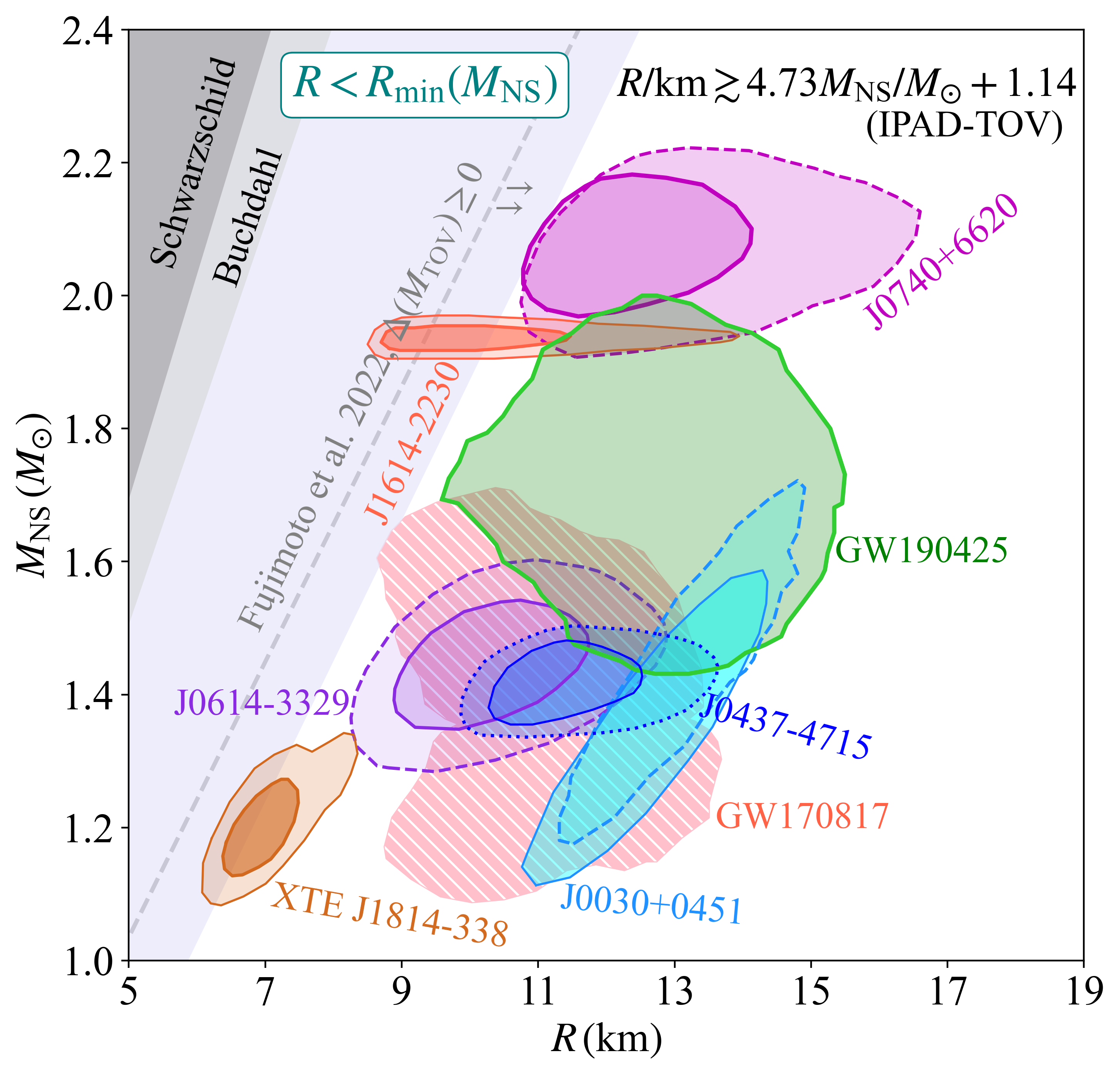}
\vspace{-15pt}
\caption{(Color Online). Representative effective NS M-R boundaries.
The dark gray, light gray, and lavender regions denote
configurations disfavored by the Schwarzschild,
Buchdahl\,\citep{Buchdahl1959}, and IPAD-TOV\,\citep{Cai23PRD}
boundaries, respectively:
$R<R_{\min}(M_{\rm{NS}})$ [cf. relation (\ref{eq_Rmin})].
The dashed line represents the boundary
based on the conjectured nonnegativity of the
trace anomaly\,\citep{Fuji22}.
The colored contours represent the observationally inferred 
M-R regions from
GW170817\,\citep{Abbott2018} and GW190425\,\citep{Abbott20ApJL}, 
and NICER measurements of PSR J0030+0451
\,\citep{Riley19ApJL,Miller19ApJL}, PSR J0740+6620
\,\citep{Riley2021,Miller2021}, PSR J0437-4715
\,\citep{Choudhury24ApJL}, XTE J1814-338\,\citep{Kini24MNRAS}, 
PSR J0614-3329\,\citep{Mauviard25ApJ} and 
PSR J1614-2230\,\citep{Mauviard26}.
}
\label{fig_CausalityB}
\end{figure}

As an effective rather than a fundamental constraint,
the boundary may occasionally be violated by individual
theoretical EOSs.
While the properties of dense matter in general can be
investigated through terrestrial experiments and nuclear
theory\,\citep{Dexheimer2021,Huth2022,Pang23NC,Tsang24NatAstro,Koehn25PRX,Reed26CQG,Xie2026SCPMA}, an effective M-R boundary concerns the macroscopic
structure of matter under intense gravity.
Its validity for realistic NSs can be directly tested
only through astronomical observations.
Imagine a population of NSs with precisely measured masses
and radii: their distribution relative to the boundary
would provide a test of this emergent structural constraint.
Despite its restrictive nature, the IPAD-TOV boundary is
remarkably consistent with a broad range of existing
observations, as illustrated in FIG.\,\ref{fig_CausalityB},
particularly those associated with
PSR J0740$+$6620\,\citep{Riley2021,Miller2021},
GW170817\,\citep{Abbott2018}, GW190425\,\citep{Abbott20ApJL},
and PSR J0614-3329\,\citep{Mauviard25ApJ}.

It is also noteworthy that the IPAD-TOV boundary is consistent 
with the relatively small mass and radius inferred for 
XTE J1814-338\,\citep{Kini24MNRAS}. Our estimate of $M_{\rm{TOV}}$, however, remains largely
unchanged when the lowest mass point at $1.2\,M_\odot$
is excluded from the extrapolation of $\Psi$. In addition, the recent M-R inference for 
PSR J1614-2230\,\citep{Mauviard26} introduces some tension 
but does not exclude the boundary within its reported uncertainties. 
This tension is itself of physical interest: more precise
determinations of the mass and radius of this pulsar
may provide a particularly discriminating test of the
effective causality boundary.

{It is important to recognize what relation (\ref{eq_IPAD_boundary}) 
does and does not constrain.} The boundary itself does not impose 
an upper limit on stellar mass; a more massive NS is permitted 
by this boundary provided that its radius is sufficiently large. 
It nevertheless implies an effective upper limit on the NS
compactness, $M_{\rm{NS}}/R\lesssim0.312$, consistent with,
yet more restrictive than, previously established physical
bounds on this quantity\,\citep{Cai25EPJA,Rezzolla26SciPost}.
Notably, this limit lies below the critical compactness
of $1/3$ required for the existence of an exterior photon
sphere\,\citep{Essick24ApJL}.
The constraining power of the effective causality boundary
becomes increasingly pronounced toward higher stellar masses.
For a canonical NS of $1.4\,M_\odot$, 
relation (\ref{eq_IPAD_boundary}) requires only 
$R\gtrsim7.76\,{\rm{km}}$, a rather weak restriction compared 
with current radius measurements. For a $2.0\,M_\odot$ NS, 
the corresponding lower limit increases to $10.60\,{\rm{km}}$, 
already entering the radius regime of considerable observational 
and theoretical interest. The effectiveness of the boundary for 
massive NSs reflects the ability of the IPAD-TOV framework to 
constrain limiting properties of relativistic stellar structure. 
It is precisely this increasing constraining power toward higher 
masses that makes the boundary particularly useful for estimating 
$M_{\rm{TOV}}$.

The IPAD-TOV boundary is not the only possible effective 
restriction on the NS M-R plane. An alternative boundary was suggested by
\citet{Fuji22} based on the conjectured non-negativity of the normalized trace anomaly, $\Delta\equiv1/3-P/\varepsilon$. Although its 
physical origin differs from that of relation (\ref{eq_IPAD_boundary}), 
it provides another useful restriction on the structure of massive 
NSs. As we shall demonstrate, the condition $\Psi=0$ alone leaves 
considerable freedom in the inferred maximum mass. Combining it 
with a sufficiently restrictive and physically motivated structural 
boundary, however, substantially reduces this freedom.
The significance of an effective causality boundary thus lies
not in prescribing the maximum mass, but in restricting the
stellar configurations at which it can be realized.

\section*{\small\bfseries 3. Diverse Ensembles of 60000 EOSs:
From Observational Constraints to the Maximum Mass}

As discussed above, an effective causality boundary restricts 
the allowed configurations of NSs but does not by itself determine 
their maximum mass. Combining such a boundary with the fundamental 
condition $\Psi=0$, however, offers a promising route to estimating 
$M_{\rm{TOV}}$. Physically, while the vanishing of $\Psi$ identifies the endpoint 
of a stable stellar sequence, the effective causality boundary 
restricts where this endpoint can occur in the M-R plane.

\begin{figure}[h!]
\centering
\includegraphics[width=\columnwidth]{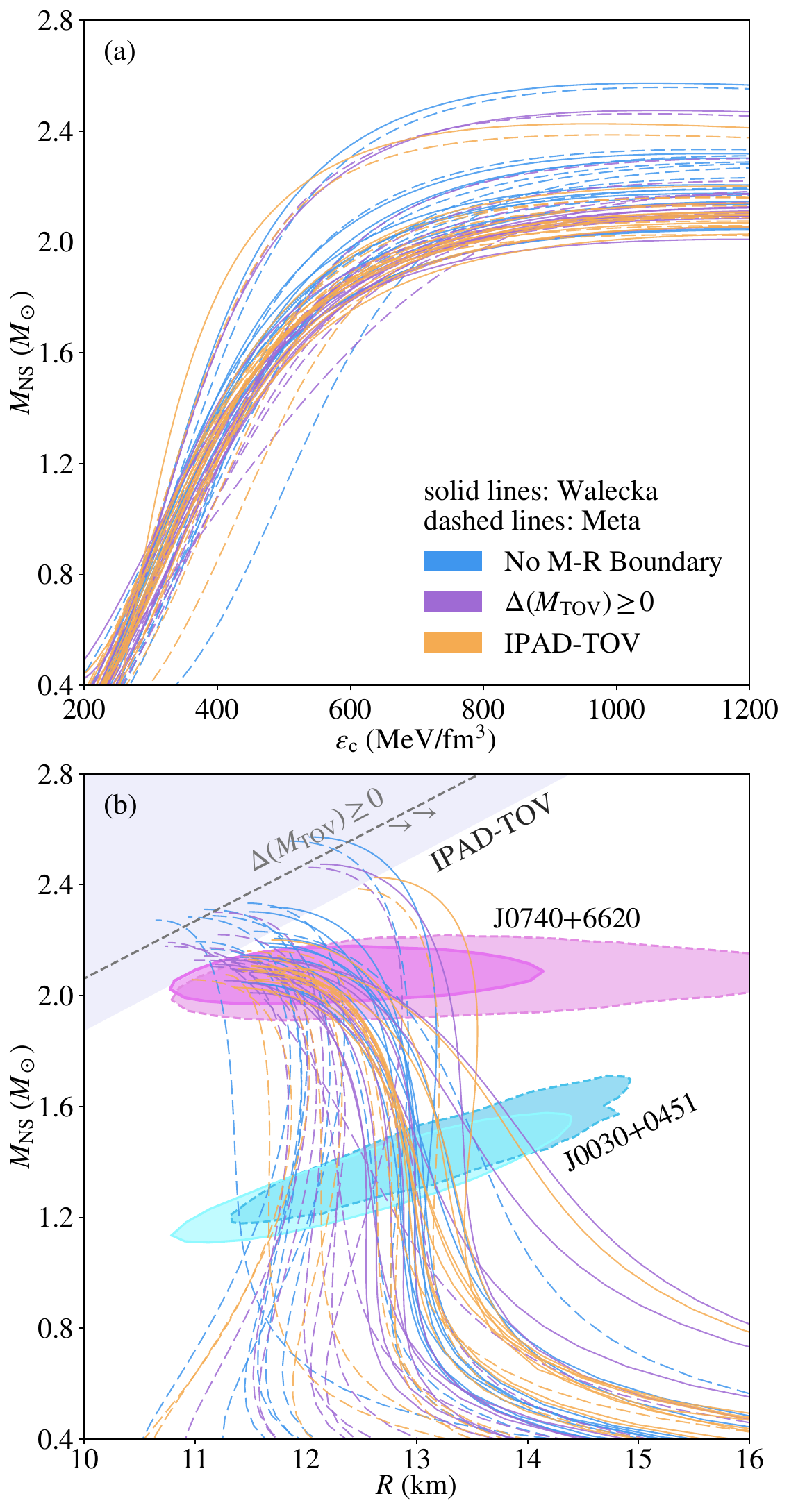}
\vspace{-15pt}
\caption{(Color Online).
(a) NS mass as a function of the central energy density 
$\varepsilon_{\rm{c}}$ and (b) the corresponding M-R relations 
for ten representative EOSs from each of the six ensembles.
Solid and dashed curves denote EOSs from the nonlinear Walecka 
and nuclear meta-model classes, respectively.
Blue, purple, and orange curves correspond to ensembles 
constructed with no additional M-R boundary, the M-R boundary 
with $\Delta(M_{\rm{TOV}})\geq0$\,\citep{Fuji22}, and the IPAD-TOV boundary, respectively.
The cyan and magenta shaded regions in panel (b) indicate 
the observationally inferred M-R regions of 
PSR J0030$+$0451\,\citep{Riley19ApJL,Miller19ApJL} and 
PSR J0740$+$6620\,\citep{Riley2021,Miller2021}, respectively.
}
\label{fig_MR}
\end{figure}

To explore this possibility and assess its sensitivity to the
underlying description of dense matter, we construct six
independently sampled EOS ensembles from two distinct classes
of EOSs: those based on the nonlinear Walecka
model\,\citep{Serot1986} and the nuclear
meta-model\,\citep{Shi26PRD}.
All EOSs incorporate empirical constraints on nuclear matter
parameters around saturation density, with the theoretical
frameworks and adopted parameter ranges detailed in the Appendix.
The broad ranges of nuclear matter parameters explored,
particularly within the meta-model, allow us to sample
even extreme EOSs against which the robustness of our
approach can be tested.
In addition, they satisfy $M_{\rm{TOV}}\geq2.01\,M_\odot$
\,\citep{Miller2021} and $\Lambda_{1.4}\leq580$
\,\citep{Abbott2018}, with $\Lambda_{1.4}$ being the
dimensionless tidal deformability of a $1.4\,M_\odot$ NS.
Their M-R sequences are required to intersect the
observationally inferred M-R regions of
PSR J0030$+$0451\,\citep{Riley19ApJL,Miller19ApJL} and
PSR J0740$+$6620\,\citep{Riley2021,Miller2021}.
All EOSs satisfy microscopic stability and causality, $0\leq s^2\leq1$,
up to the central energy density of their maximum-mass
configurations.
For each EOS class, we construct three ensembles, each comprising
$10^4$ distinct EOSs, that differ only in the additional M-R
restrictions imposed on their maximum-mass configurations:
(i) no additional M-R boundary is imposed;
(ii) the maximum-mass configuration is required to lie within
the region under the conjecture of a nonnegative normalized trace anomaly\,\citep{Fuji22}; and
(iii) the maximum-mass configuration is required to satisfy
the IPAD-TOV boundary\,\citep{Cai23PRD} given by  (\ref{eq_IPAD_boundary}).

FIG.\,\ref{fig_MR} illustrates the 
$M_{\rm{NS}}$-$\varepsilon_{\rm{c}}$ (panel (a)) and M-R relations (panel (b))
for 10 representative EOSs from each ensemble. Despite the 
common nuclear physics and astrophysical constraints, these 
EOSs generate remarkably diverse stellar sequences, with 
$R_{1.4}$ spanning about $11$-$15\,{\rm{km}}$ and 
$M_{\rm{TOV}}$ reaching approximately $2.6\,M_\odot$. 
It is particularly noteworthy that such large maximum masses 
are compatible with the empirical constraints from terrestrial 
nuclear experiments, as well as the astrophysical constraints 
adopted here. Nevertheless, a maximum mass of $2.6\,M_\odot$ 
obtained in this way is a prediction of an individual EOS rather 
than a determination of the physical maximum mass of NSs. 
The distinction is important: the EOS may remain poorly 
constrained in the density regime that determines its maximum-mass 
configuration, even when it successfully describes NSs at lower 
masses.

The NS M-R relation over the mass interval 
$1.2$-$2.0\,M_\odot$ is comparatively well
constrained by astronomical observations
\,\citep{Abbott2018,Riley19ApJL,Miller19ApJL,Riley2021,Miller2021}.
Although these NSs have not yet reached the stability limit,
the factor $\Psi$, characterizing their structural response
to increasing $\varepsilon_{\rm{c}}$, provides a quantitative
probe of their approach to this limit.
We focus on the behavior of $\Psi$ within this relatively
well-constrained mass interval, rather than its detailed
behavior at higher masses predicted by individual EOSs.
How much information about the maximum mass is encoded
in the behavior of $\Psi$ at these lower masses?
This is the question we address in the following.

\section*{\small\bfseries 4. Extraction of the Maximum Mass via the 
Vanishing of the Mass Log-Stability Slope and Effective M-R Boundaries}

\begin{figure}[h!]
\centering
\includegraphics[width=\columnwidth]{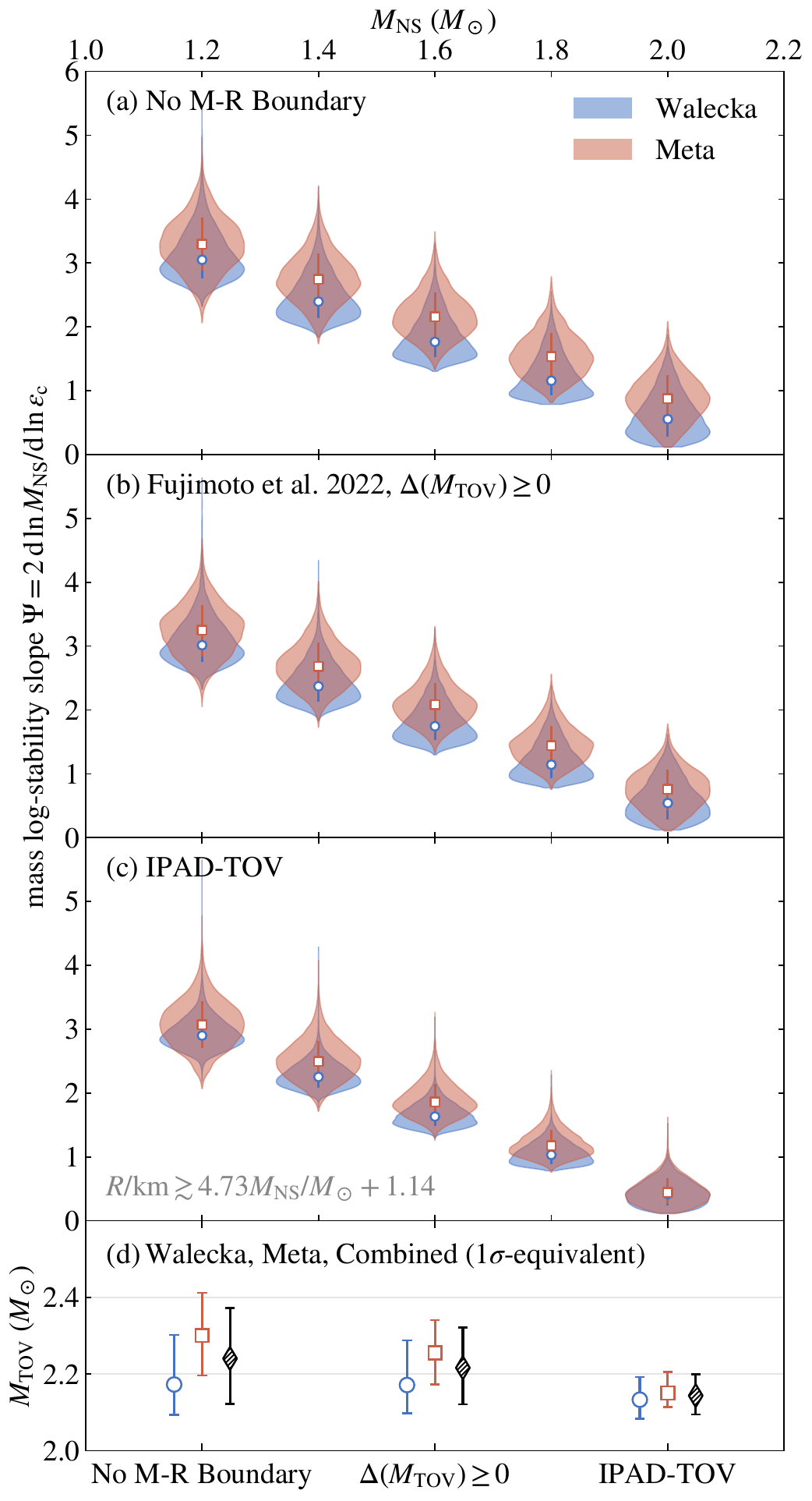}
\vspace{-15pt}
\caption{(Color Online).
Distributions of the mass log-stability slope $\Psi$ at five
selected NS masses for the Walecka and meta-model ensembles
constructed (a) without an additional M-R boundary,
(b) with the M-R boundary of $\Delta(M_{\rm{TOV}})\geq0$\,\citep{Fuji22}, and
(c) with the IPAD-TOV effective causality boundary
\,\citep{Cai23PRD}.
Circles and squares indicate the medians for the Walecka
and meta-model ensembles, respectively, with vertical bars
spanning the 16th to 84th percentiles.
(d) Estimates of $M_{\rm{TOV}}$ obtained by extrapolating
the corresponding $\Psi$-$M_{\rm{NS}}$ relations to $\Psi=0$.
Diamonds denote the results by combining the two
EOS ensembles with equal weights, with vertical bars
indicating the corresponding extrapolation intervals.
}
\label{fig_psi}
\end{figure}

The approach to the maximum mass may be more universal than
the stellar structure itself. Despite the considerable
diversity in stellar radii and central energy densities
illustrated in FIG.\,\ref{fig_MR}, we find a remarkably
similar behavior of the factor $\Psi$
as NSs approach their respective limits of stability.
For each EOS in the six ensembles, we extract $\Psi$ at five
equally spaced masses, $M_{\rm{NS}}/M_\odot=1.2$, $1.4$, $1.6$,
$1.8$, and $2.0$, within the observationally better constrained
region of the M-R plane.
The resulting distributions are shown in panels (a)-(c)
of FIG.\,\ref{fig_psi}.

Two features of FIG.\,\ref{fig_psi} are particularly revealing. 
Reading the figure vertically, one finds that, at a fixed NS mass, 
the distributions of $\Psi$ for both EOS classes generally become 
narrower as increasingly restrictive M-R boundaries are imposed. 
Reading the figure horizontally, one observes how the differences 
between the two EOS classes evolve with increasing NS mass. 
Without an additional M-R boundary, appreciable differences 
persist even at $2.0\,M_\odot$, as seen in panel (a) of 
FIG.\,\ref{fig_psi}. These differences become progressively 
smaller toward higher masses when more restrictive M-R boundaries 
are imposed. Most strikingly, under the IPAD-TOV effective 
causality boundary\,\citep{Cai23ApJ,Cai23PRD}, the two distributions 
at $2.0\,M_\odot$ become nearly indistinguishable, as seen in 
panel (c) of FIG.\,\ref{fig_psi}. Two distinct descriptions 
of dense matter thus yield nearly the same structural response 
for a massive NS when the maximum-mass configurations of their 
respective sequences are subject to a sufficiently restrictive 
causality boundary.

The differences between the two EOS classes at lower masses 
are not a drawback of our approach but reflect the genuine 
diversity of stellar structures permitted by different 
descriptions of dense matter. Ordinary NSs and self-bound 
quark stars provide an illustrative example\,\citep{Oertel2017,Baym2018}: their M-R 
sequences may evolve in opposite directions with increasing 
mass, yet both exhibit a similar turning point in mass at the end 
of their stable sequences. 
Quite different M-R relations at lower masses can therefore 
coexist with qualitatively similar behavior near the maximum 
mass. A physical restriction on the maximum-mass configuration 
can thus be particularly useful even when the structure of 
low-mass stars remains uncertain.

Equally remarkable is the nearly linear decrease of $\Psi$ 
with increasing NS mass across all six ensembles. As an NS 
becomes more massive, increasing its central energy density 
becomes progressively less effective in increasing its mass 
in a logarithmic sense. Despite the diversity of the underlying 
EOSs, this weakening of the mass response follows a surprisingly 
simple pattern over the mass interval considered. The nearly 
linear behavior is exhibited not only by the medians but also 
by the 16th and 84th percentiles of the $\Psi$ distributions, 
which we describe by
\begin{equation}
\Psi_p(M_{\rm{NS}})\approx a_p\frac{M_{\rm{NS}}}{M_\odot}+b_p,
~~ p=16,50,84.
\label{eq_Psi_fit}
\end{equation}
All these linear fits yield coefficients of determination 
$\gtrsim0.99$. Thus, while the magnitude of $\Psi$ at a given 
mass retains some sensitivity to the underlying EOS class, 
its nearly linear mass dependence is a common feature of 
all six ensembles. This behavior is further supported by our calculations 
using a range of widely used EOSs from the literature\,\citep{Typel2015}, 
spanning microscopic nucleonic models, relativistic and 
non-relativistic density-functional approaches, EOSs 
incorporating hyperons or $\Delta$ isobars, and hybrid 
hadron-quark EOSs.

Motivated by this common scaling and the fundamental condition
$\Psi=0$ at the maximum mass, we extrapolate
Eq.\,(\ref{eq_Psi_fit}) to obtain
$M_{\rm{TOV}}^{(p)}/M_\odot=-b_p/a_p$.
We adopt $M_{\rm{TOV}}^{(50)}$ as the central estimate,
with $M_{\rm{TOV}}^{(16)}$ and $M_{\rm{TOV}}^{(84)}$
defining the extrapolation interval associated with the
central 68\% ($1\sigma$-equivalent) of the
$\Psi$ distributions.
For each M-R boundary condition, we also combine the two EOS 
ensembles with equal weights and repeat the same procedure. 
Although each ensemble comprises $10^4$ EOSs, the results 
are already well converged with approximately 3000 
EOSs per ensemble.
As summarized in TAB.\,\ref{tab_MTOV} and illustrated in
panel (d) of FIG.\,\ref{fig_psi}, increasingly restrictive
M-R boundaries bring the estimates of $M_{\rm{TOV}}$ from
the two EOS classes into progressively closer agreement
while narrowing their extrapolation intervals.
Combining with equal weights the two EOS ensembles subject
to the IPAD-TOV boundary, we obtain
$M_{\rm{TOV}}\approx2.14^{+0.06}_{-0.05}\,M_\odot$. Despite considerable differences in physical assumptions
and observational inputs, recent estimates of
$M_{\rm{TOV}}$ cluster around $2.1$-$2.3\,M_\odot$\,\citep{Cai25EPJA}.
Our result lends further support to this emerging picture.

\setlength{\intextsep}{8pt}
\setlength{\textfloatsep}{4pt}
\renewcommand*{\tablename}{\small TAB.}
\begin{table}[h!]
\centering
\renewcommand{\arraystretch}{1.}
\setlength{\tabcolsep}{4pt}
\hspace*{-0.8cm}
\begin{tabular}{ccccc}
\hline\hline
M-R boundary & Walecka & Meta & Combined & Diff.\\
\hline
No additional boundary 
& $2.17^{+0.13}_{-0.08}$ 
& $2.30^{+0.11}_{-0.10}$ 
& $2.24^{+0.13}_{-0.12}$
& $5.8\%$ \\[2pt]
$\Delta(M_\rm{TOV})\geq0$
& $2.17^{+0.12}_{-0.07}$ 
& $2.26^{+0.08}_{-0.08}$ 
& $2.22^{+0.11}_{-0.10}$
& $4.1\%$ \\[2pt]
IPAD-TOV 
& $2.13^{+0.06}_{-0.05}$ 
& $2.15^{+0.05}_{-0.04}$ 
& $2.14^{+0.06}_{-0.05}$
& $0.9\%$ \\[2pt]
\hline\hline
\end{tabular}
\caption{
Estimates of $M_{\rm{TOV}}$ (in units of $M_\odot$)
from extrapolating the $\Psi$-$M_{\rm{NS}}$ relations
to $\Psi=0$ under different M-R boundary
conditions\,\citep{Cai23PRD,Fuji22}.
The central values and extrapolation intervals follow from the
median and the 16th and 84th percentile relations of $\Psi$.
The last column gives the absolute difference between
the two EOS class estimates relative to their mean.}
\label{tab_MTOV}
\vspace{-10pt}
\end{table}

How sensitive is the inferred $M_{\rm{TOV}}$ to the inclusion
of the choice of mass points? To address this question, 
we repeat the extrapolation using only the last four, the last 
three, or the middle three of the five mass points. 
For each of the three M-R boundary conditions, the central 
estimates of $M_{\rm{TOV}}$ obtained from the combined EOS 
ensembles change by less than 1\%. 
The weak sensitivity to the inclusion of the $1.2\,M_\odot$ 
mass point is reassuring given the potentially considerable 
diversity of the M-R relations of low-mass NSs, as discussed 
in connection with XTE J1814-338\,\citep{Kini24MNRAS} above. Remarkably, even the three mass points between 
$1.4$ and $1.8\,M_\odot$ already contain sufficient information, 
within our approach, to yield a nearly unchanged estimate 
of $M_{\rm{TOV}}$.

Although the maximum mass is reached only at the end of a
stable stellar sequence, its imprint is already present well
before that point. The nearly linear decrease of $\Psi$
reveals how this limit is approached, while an effective
causality boundary restricts where it can be reached in
the M-R plane. Neither ingredient alone provides a comparably tight
estimate of $M_{\rm{TOV}}$.
Together, however, they enable its extraction without
requiring precise knowledge of the EOS near the
maximum-mass configuration.

\section*{\small\bfseries 5. Physical Interpretation, Implications and Perspectives}

Why is the approach to $M_{\rm{TOV}}$ seemingly less sensitive
to the EOS than the stellar structure itself?
Part of the answer may lie in the logarithmic nature of $\Psi$.
Writing the NS mass in the form
$M_{\rm{NS}}=B_{\rm{EOS}}h_{\rm{EOS}}(\vartheta)$,
with $\vartheta=\varepsilon_{\rm{c}}/D_{\rm{EOS}}$, where
$B_{\rm{EOS}}$ and $D_{\rm{EOS}}$ may be associated with characteristic
mass and energy density scales, respectively, one obtains
$\Psi=2\vartheta h'_{\rm{EOS}}(\vartheta)/h_{\rm{EOS}}(\vartheta)$,
in which the explicit EOS-dependent scale factors cancel.
In addition, correlated EOS uncertainties in the stellar mass
and its density derivative may partially cancel in their ratio.
More fundamentally, the intrinsic TOV scalings
$M_{\rm{NS}}=Q\widehat{M}_{\rm{NS}}$ and
$R=\ell\widehat{R}$,
with $Q=c^4/\sqrt{4\pi G^3\varepsilon_{\rm{c}}}$ and
$\ell=c^2/\sqrt{4\pi G\varepsilon_{\rm{c}}}$
(restoring $c$ and $G$ here)\,\citep{Cai23ApJ},
naturally introduce characteristic mass and length scales.
For a typical central energy density of
massive NSs, $\varepsilon_{\rm{c}}\sim1\,\rm{GeV}/\rm{fm}^3$,
the scales $Q$ and $\ell$ already capture the characteristic
magnitudes of NS masses and radii. The intrinsic mass scaling then leads to
$\Psi=-1+2{\rm{d}}\ln\widehat{M}_{\rm{NS}}/
{\rm{d}}\ln\varepsilon_{\rm{c}}$.
The universal term ``$-1$'' reflects the very nature of
NSs as self-gravitating systems\,\citep{Hartle1978}:
the characteristic mass scale $Q$ set by gravity
decreases with increasing central energy density,
irrespective of the underlying EOS.
The maximum mass is reached precisely when the relative
decrease in $Q$ is compensated by the relative growth of
the dimensionless stellar mass $\widehat{M}_{\rm{NS}}$.
Thus, the construction of $\Psi$ not only suppresses some
of the non-universal information but also isolates a universal
gravitational contribution that naturally favors its vanishing.
These complementary features may underlie the effectiveness
of $\Psi$ in capturing the approach to the stability limit
across diverse EOSs.

An immediate implication of our estimate
$M_{\rm{TOV}}\approx2.14\,M_\odot$ concerns the radii of NSs
approaching their limit of stability.
The IPAD-TOV effective causality boundary implies
$R_{\rm{TOV}}\gtrsim11.26\,{\rm{km}}$.
This constraint may be particularly relevant to very massive
pulsars such as PSR J2215$+$5135\,\citep{Farhang26},
whose mass could be close to the estimated maximum mass.
Thus, while observations of individual NSs help constrain
the maximum mass, an estimate of the latter may, in turn,
provide useful constraints on the radii of individual massive NSs.

Beyond the maximum mass, the interplay between causality
and stellar stability may have broader physical significance.
The maximum mass is intimately connected to other intrinsic
bounds on dense matter and relativistic stellar structure,
including those on the sound speed, central EOS-parameter,
and stellar compactness
\,\citep{Komoltsev22PRL,Annala24NC,Saes24PRD,Ecker25NC,Gorda26ApJ,Kurkela26,Legred26PRD}.
These connections suggest a unified framework for exploring
different physical limits of NSs.
Of fundamental importance is the prospect of using
increasingly precise and accurate NS mass and radius
measurements\,\citep{Rutherford24ApJL,Koehn25PRX,Guver26ApJ,
Miller26J0614,Ofengeim26}
not only to test theoretically predicted M-R boundaries
but also to establish new effective ones, thereby deepening
our understanding of the intrinsic limits of strongly
interacting matter under intense gravity.

\section*{\small\bfseries 6. Conclusion}

{\it A physical limit can be understood not only by examining
where it is reached, but also by exploring how it is approached.}
Our findings reveal that the maximum mass of spherical NSs
can be inferred, with weak EOS-model dependence, by combining
the structural response of observationally constrained,
less massive NSs with effective causality boundaries
in the M-R plane.
Its emergence reflects a deep interplay between causality,
stellar stability, and the intrinsic bounds governing
relativistic stellar structure.\\

{\it Acknowledgements: This work was supported in part by the National Natural Science Foundation of China under contract Nos. 12688101 and 12547102, and the STCSM under Grant Nos.~23590780100 and 23JC1400200. 
}

\setcounter{section}{0}
\setcounter{subsection}{0}
\setcounter{equation}{0}
\renewcommand{\thesection}{\Alph{section}}
\renewcommand{\theequation}{\thesection\arabic{equation}}

\renewcommand\theequation{a\arabic{equation}}

\section*{\small\bfseries Appendix: Construction of the EOS Ensembles}
\label{app_EOS}
We first consider the nuclear meta-model class\,\citep{ZLX2018,Shi26PRD},
in which the energy per nucleon of symmetric nuclear matter (SNM)
$E_0(\rho)$ and the symmetry energy $E_{\rm{sym}}(\rho)$
are expanded about the saturation density $\rho_0$ to fourth
and third order, respectively, in
$\chi\equiv(\rho-\rho_0)/3\rho_0$.
The nuclear matter parameters are sampled over the following
ranges\,\citep{Shi26PRD}:
$0.145\,{\rm{fm}}^{-3}\leq\rho_0\leq0.175\,{\rm{fm}}^{-3}$,
$-17\,{\rm{MeV}}\leq E_0(\rho_0)\leq-15\,{\rm{MeV}}$,
$220\,{\rm{MeV}}\leq K_0\equiv
9\rho_0^2\d^2E_0(\rho)/\d\rho^2|_{\rho_0}\leq260\,{\rm{MeV}}$,
$-600\,{\rm{MeV}}\leq J_0\equiv
27\rho_0^3\d^3E_0(\rho)/\d\rho^3|_{\rho_0}\leq0\,{\rm{MeV}}$,
as well as
$0\leq I_0\equiv
81\rho_0^4\d^4E_0(\rho)/\d\rho^4|_{\rho_0}\leq2000\,{\rm{MeV}}$
for the EOS of SNM,
together with
$29\,{\rm{MeV}}\leq E_{\rm{sym}}(\rho_0)\leq35\,{\rm{MeV}}$,
$30\,{\rm{MeV}}\leq L\equiv
3\rho_0\d E_{\rm{sym}}(\rho)/\d\rho|_{\rho_0}\leq90\,{\rm{MeV}}$,
$-300\,{\rm{MeV}}\leq K_{\rm{sym}}\equiv
9\rho_0^2\d^2E_{\rm{sym}}(\rho)/\d\rho^2|_{\rho_0}\leq0\,{\rm{MeV}}$,
and
$200\,{\rm{MeV}}\leq J_{\rm{sym}}\equiv
27\rho_0^3\d^3E_{\rm{sym}}(\rho)/\d\rho^3|_{\rho_0}
\leq1000\,{\rm{MeV}}$
for the symmetry energy.
The broad ranges of these coefficients provide considerable
freedom in the high-density behavior of both SNM and the
symmetry energy, allowing even extreme EOSs to be explored.

In the nonlinear Walecka model class within the mean field
approximation\,\citep{Serot1986,Li22ApJ,Cui2025NST}, we adopt the same
sampling ranges for $\rho_0$, $E_0(\rho_0)$, $K_0$, $J_0$,
$E_{\rm{sym}}(\rho_0)$, and $L$ as in the meta-model.
We additionally sample the nucleon Dirac effective mass over
$0.5\leq M_0^*/M_{\rm{N}}\leq0.7$, with
$M_{\rm{N}}=939\,{\rm{MeV}}$ being the nucleon rest mass.
At the cross density
$\rho_{\rm{cr}}\approx0.11\,{\rm{fm}}^{-3}$, we further adopt
$26.15\,{\rm{MeV}}\leq E_{\rm{sym}}(\rho_{\rm{cr}})
\leq27.15\,{\rm{MeV}}$ and
$35\,{\rm{MeV}}\leq L(\rho_{\rm{cr}})\leq55\,{\rm{MeV}}$
\,\citep{ZC23PRC}.
Unlike the meta-model, in which the higher-order coefficients
are sampled independently, their values in the Walecka model
are governed by the underlying meson fields and their
interactions.
The two models thus explore the density dependence of nuclear
matter properties in physically distinct and complementary ways,
substantially enhancing the diversity of the EOSs considered here.

For both classes, the EOSs of cold, $\beta$-equilibrated,
and charge-neutral NS matter, including the crust, are
constructed following standard procedures\,\citep{BPS71,Iida1997}.
The resulting EOS ensembles provide a broad physical basis
for assessing the sensitivity of our findings to the
uncertainties in the high-density behavior of nuclear matter.
Of particular interest is whether the intrinsic stellar
structure scalings persist despite substantial variations
in the underlying EOSs, thereby reflecting more general
properties of relativistic self-gravitating systems rather
than specific descriptions of dense matter.

\end{CJK*}


\begin{thebibliography}{}


\expandafter\ifx\csname natexlab\endcsname\relax
\def\natexlab#1{#1}\fi

\providecommand{\url}[1]{\href{#1}{#1}}
\providecommand{\dodoi}[1]{doi:~\href{https://doi.org/#1}{\nolinkurl{#1}}}
\providecommand{\doeprint}[1]{\href{https://ascl.net/#1}{\nolinkurl{https://ascl.net/#1}}}
\providecommand{\doarXiv}[1]{\href{https://arxiv.org/abs/#1}{\nolinkurl{https://arxiv.org/abs/#1}}}


\bibitem[Abbott et~al.(2018)]{Abbott2018}
Abbott, B.~P., Abbott, R., Abbott, T.~D., et~al. 2018,
Phys. Rev. Lett., 121, 161101,
\dodoi{10.1103/PhysRevLett.121.161101}

\bibitem[{Abbott {et~al.}(2020)Abbott, Abbott, Abbott, {et~al.}}]{Abbott20ApJL}
Abbott, B.~P., Abbott, R., Abbott, T.~D., {et~al.} 2020,
  \apjl, 892, L3,
  \dodoi{10.3847/2041-8213/ab75f5}


\bibitem[Annala et al.(2024)]{Annala24NC}
Annala, E., Gorda, T., Hirvonen, J., et~al.
2024, Nature Communications, 15, 21,
\dodoi{10.1038/s41467-023-44051-y}


\bibitem[Baym et~al.(1971)]{BPS71}
Baym, G., Pethick, C., \& Sutherland, P. 1971,
ApJ, 170, 299,
\dodoi{10.1086/151216}
  
\bibitem[{Baym {et~al.}(2018)Baym, Hatsuda, Kojo, Powell, Song, \&
  Takatsuka}]{Baym2018}
Baym, G., Hatsuda, T., Kojo, T., {et~al.} 2018, Reports on Progress in Physics,
  81, 056902, \dodoi{10.1088/1361-6633/aaae14}


\bibitem[{Buchdahl(1959)}]{Buchdahl1959}
Buchdahl, H.~A. 1959, Phys. Rev., 116, 1027,
  \dodoi{10.1103/PhysRev.116.1027}


\bibitem[{Cai et~al.(2023a)}]{Cai23ApJ}
Cai, B.-J., Li, B.-A., \& Zhang, Z. 2023a, ApJ, 952, 147, \dodoi{10.3847/1538-4357/acdef0}

\bibitem[{Cai et~al.(2023b)}]{Cai23PRD}
Cai, B.-J., Li, B.-A., \& Zhang, Z. 2023b, Phys. Rev. D, 108, 103041, \dodoi{10.1103/PhysRevD.108.103041}


\bibitem[{Cai \& Li(2025)}]{Cai25EPJA}
Cai, B.-J., \& Li, B.-A. 2025,
  Eur. Phys. J. A, 61, 55,
  \dodoi{10.1140/epja/s10050-025-01507-7}

  
\bibitem[{Cai et~al.(2026)}]{Cai26PRDTA}
Cai, B.-J., Li, B.-A., \& Ma, Y.-G. 2026, Phys. Rev. D, 113, 023002, \dodoi{10.1103/nbmw-k5fs}

\bibitem[{Chatziioannou et~al.(2025)}]{Chatziioannou2025RMP}
Chatziioannou, K., Cromartie, H.~T., Gandolfi, S., Tews, I., Radice, D., Steiner, A.~W., \& Watts, A.~L. 2025, Rev. Mod. Phys., 97, 045007, \dodoi{10.1103/ymsq-cfcw}

\bibitem[{Chen {et~al.}(2026)Chen, Gao, Huang, Tang, \& Fan}]{Chen26ApJ}
Chen, Y., Gao, B., Huang, Y.-J., Tang, S.-P., \& Fan, Y.-Z. 2026,
  \apj, 1008, 114,
  \dodoi{10.3847/1538-4357/ae90af}

\bibitem[{Choudhury {et~al.}(2024)Choudhury, Salmi, Vinciguerra,
  {et~al.}}]{Choudhury24ApJL}
Choudhury, D., Salmi, T., Vinciguerra, S., {et~al.} 2024,
  \apjl, 971, L20,
  \dodoi{10.3847/2041-8213/ad5a6f}

\bibitem[Cui et~al.(2025)]{Cui2025NST}
Cui, Y., Tian, Y., Xia, C.-J., Zhang, Y.-X., \& Li, Z.-X. 2025,
Nucl. Sci. Tech., 36, 141,
\dodoi{10.1007/s41365-025-01734-z}
  
\bibitem[{Dexheimer {et~al.}(2021)Dexheimer, Noronha, Noronha-Hostler, Yunes,
  \& Ratti}]{Dexheimer2021}
Dexheimer, V., Noronha, J., Noronha-Hostler, J., Yunes, N., \& Ratti, C. 2021,
  Journal of Physics G: Nuclear and Particle Physics, 48, 073001,
  \dodoi{10.1088/1361-6471/abe104}

\bibitem[Ecker et al.(2025)]{Ecker25NC}
Ecker, C., Gorda, T., Kurkela, A., \& Rezzolla, L.
2025, Nature Communications, 16, 1320,
\dodoi{10.1038/s41467-025-56500-x}

\bibitem[Essick(2024)]{Essick24ApJL}
Essick, R. 2024, ApJL, 973, L50,
\dodoi{10.3847/2041-8213/ad7399}




\bibitem[{Farhang et~al.(2026)}]{Farhang26}
Farhang, A., Shakeri, S., Khosroshahi, H., et al. 2026,
arXiv:2611.34325,
\dodoi{10.48550/arXiv.2611.34325}

\bibitem[{Fujimoto {et~al.}(2022)Fujimoto, Fukushima, McLerran, \&
  Prasza\l{}owicz}]{Fuji22}
Fujimoto, Y., Fukushima, K., McLerran, L.~D., \& Prasza\l{}owicz, M. 2022,
  Phys. Rev. Lett., 129, 252702, \dodoi{10.1103/PhysRevLett.129.252702}

\bibitem[Golomb et~al.(2025)]{Golomb25PRD}
Golomb, J., Legred, I., Chatziioannou, K., \& Landry, P.
2025, Phys. Rev. D, 111, 023029,
\dodoi{10.1103/PhysRevD.111.023029}

\bibitem[Gorda et~al.(2026)]{Gorda26ApJ}
Gorda, T., Komoltsev, O., Kurkela, A., \& Sunde, E.
2026, ApJ, 1002, 40,
\dodoi{10.3847/1538-4357/ae552a}

\bibitem[G{\"u}ver et~al.(2026)]{Guver26ApJ}
G{\"u}ver, T., Psaltis, D., {\"O}zel, F., \& Zhao, T.
2026, ApJ, 997, 266,
\dodoi{10.3847/1538-4357/ae3373}

\bibitem[{Hartle(1978)}]{Hartle1978}
Hartle, J.~B. 1978, Physics Reports, 46, 201,
  \dodoi{10.1016/0370-1573(78)90140-0}


\bibitem[{{Huth} {et~al.}(2022){Huth}, {Pang}, {Tews}, {Dietrich}, {Le
  F{\`e}vre}, {Schwenk}, {Trautmann}, {Agarwal}, {Bulla}, {Coughlin}, \& {Van
  Den Broeck}}]{Huth2022}
{Huth}, S., {Pang}, P. T.~H., {Tews}, I., {et~al.} 2022, \nat, 606, 276,
  \dodoi{10.1038/s41586-022-04750-w}
  

\bibitem[{Iida \& Sato(1997)}]{Iida1997}
Iida, K., \& Sato, K. 1997, \apj, 477, 294,
  \dodoi{10.1086/303685}

\bibitem[{Kalogera \& Baym(1996)}]{Kalogera1996}
Kalogera, V., \& Baym, G. 1996, ApJL, 470, L61,
  \dodoi{10.1086/310296}

\bibitem[{Kini {et~al.}(2024)Kini, Salmi, Vinciguerra,
  {et~al.}}]{Kini24MNRAS}
Kini, Y., Salmi, T., Vinciguerra, S., {et~al.} 2024,
  \mnras, 535, 1507,
  \dodoi{10.1093/mnras/stae2398}

\bibitem[Koehn et~al.(2025)]{Koehn25PRX}
Koehn, H., Rose, H., Pang, P.~T.~H., et al.
2025, Phys. Rev. X, 15, 021014,
\dodoi{10.1103/PhysRevX.15.021014}

\bibitem[Komoltsev \& Kurkela(2022)]{Komoltsev22PRL}
Komoltsev, O., \& Kurkela, A.
2022, Phys. Rev. Lett., 128, 202701,
\dodoi{10.1103/PhysRevLett.128.202701}

\bibitem[Kurkela \& Malik(2026)]{Kurkela26}
Kurkela, A., \& Malik, T.
2026, arXiv:2606.25186,
\dodoi{10.48550/arXiv.2606.25186}

\bibitem[Landau \& Lifshitz(1987)]{Landau1987}
Landau, L.~D., \& Lifshitz, E.~M. 1987,
Fluid Mechanics, 2nd ed., Vol. 6, Chap. XV
(Oxford: Pergamon Press)

\bibitem[{{Lattimer}(2021)}]{Lattimer2021}
{Lattimer}, J.~M. 2021, Annual Review of Nuclear and Particle Science, 71, 433,
  \dodoi{10.1146/annurev-nucl-102419-124827}

\bibitem[Legred \& Yunes(2026)]{Legred26PRD}
Legred, I., \& Yunes, N. 2026, Phys. Rev. D, 114, 064006,
\dodoi{10.1103/y75z-bbyk}

\bibitem[Li et~al.(2025)]{Li25SCPMA}
Li, A., et al. 2025, Sci. China Phys. Mech. Astron., 68, 119503,
\dodoi{10.1007/s11433-025-2761-4}

\bibitem[Li(2026)]{Li26PRL}
Li, B.~A. 2026, Phys. Rev. Lett., 136, 242301,
\dodoi{10.1103/b2t4-km2r}




\bibitem[{Li {et~al.}(2022)Li, Cai, Zhou, Jiang, \& Chen}]{Li22ApJ}
Li, F., Cai, B.-J., Zhou, Y., Jiang, W.-Z., \& Chen, L.-W. 2022,
  \apj, 929, 183,
  \dodoi{10.3847/1538-4357/ac5e2a}



  \bibitem[Ma(2026)]{Ma26NST}
Ma, Y.~G. 2026, Nucl. Sci. Tech., 37, 239,
\dodoi{10.1007/s41365-026-02049-3}

\bibitem[{Margalit \& Metzger(2017)}]{Mar2017}
Margalit, B., \& Metzger, B.~D. 2017,
\apjl, 850, L19,
\dodoi{10.3847/2041-8213/aa991c}

\bibitem[{Mauviard {et~al.}(2025)Mauviard, Guillot, Salmi,
  {et~al.}}]{Mauviard25ApJ}
Mauviard, L., Guillot, S., Salmi, T., {et~al.} 2025,
  \apj, 995, 60,
  \dodoi{10.3847/1538-4357/ae145d}

\bibitem[{Mauviard {et~al.}(2026)Mauviard, Guillot, Suleiman,
  {et~al.}}]{Mauviard26}
Mauviard, L., Guillot, S., Suleiman, L., {et~al.} 2026,
  arXiv:2609.00172,
  \dodoi{10.48550/arXiv.2609.00172}

\bibitem[{Miller {et~al.}(2019)Miller, Lamb, Dittmann, {et~al.}}]{Miller19ApJL}
Miller, M.~C., Lamb, F.~K., Dittmann, A.~J., {et~al.} 2019,
  \apjl, 887, L24,
  \dodoi{10.3847/2041-8213/ab50c5}

\bibitem[{Miller {et~al.}(2021)Miller, Lamb, Dittmann, Bogdanov, Arzoumanian,
  Gendreau, Guillot, Ho, Lattimer, Loewenstein, Morsink, Ray, Wolff, Baker,
  Cazeau, Manthripragada, Markwardt, Okajima, Pollard, Cognard, Cromartie,
  Fonseca, Guillemot, Kerr, Parthasarathy, Pennucci, Ransom, \&
  Stairs}]{Miller2021}
Miller, M.~C., Lamb, F.~K., Dittmann, A.~J., {et~al.} 2021, The Astrophysical
  Journal Letters, 918, L28, \dodoi{10.3847/2041-8213/ac089b}
  
\bibitem[Miller et~al.(2026)]{Miller26J0614}
Miller, M.~C., Dittmann, A.~J., Holt, I.~M., et al.
2026, arXiv:2609.00965,
\dodoi{10.48550/arXiv.2609.00965}
  
\bibitem[{Oertel {et~al.}(2017)Oertel, Hempel, Kl\"ahn, \& Typel}]{Oertel2017}
Oertel, M., Hempel, M., Kl\"ahn, T., \& Typel, S. 2017, Rev. Mod. Phys., 89,
  015007, \dodoi{10.1103/RevModPhys.89.015007}

\bibitem[Ofengeim et~al.(2026)]{Ofengeim26}
Ofengeim, D.~D., Shternin, P.~S., \& Piran, T.
2026, arXiv:2606.02966,
\dodoi{10.48550/arXiv.2606.02966}


\bibitem[{Oppenheimer \& Volkoff(1939)}]{OV1939}
Oppenheimer, J.~R., \& Volkoff, G.~M. 1939, Phys. Rev., 55, 374, \dodoi{10.1103/PhysRev.55.374}

\bibitem[Pang et~al.(2023)]{Pang23NC}
Pang, P.~T.~H., Dietrich, T., Coughlin, M.~W., et al.
2023, Nat. Commun., 14, 8352,
\dodoi{10.1038/s41467-023-43932-6}


\bibitem[Reed et~al.(2026)]{Reed26CQG}
Reed, B.~T., Armstrong, C.~L., Somasundaram, R., et al.
2026, Class. Quantum Grav., 43, 055015,
\dodoi{10.1088/1361-6382/ae49d9}

\bibitem[{Rezzolla {et~al.}(2018)Rezzolla, Most, \& Weih}]{Rezzolla2018}
Rezzolla, L., Most, E.~R., \& Weih, L.~R. 2018, ApJL, 852, L25, \dodoi{10.3847/2041-8213/aaa401}

\bibitem[Rezzolla \& Ecker(2026)]{Rezzolla26SciPost}
Rezzolla, L., \& Ecker, C. 2026, SciPost Phys., 20, 014,
\dodoi{10.21468/SciPostPhys.20.1.014}

\bibitem[{Rhoades \& Ruffini(1974)}]{Rhoades1974}
Rhoades, C.~E., \& Ruffini, R. 1974, Phys. Rev. Lett., 32, 324,
  \dodoi{10.1103/PhysRevLett.32.324}

\bibitem[{Riley {et~al.}(2019)Riley, Watts, Bogdanov, {et~al.}}]{Riley19ApJL}
Riley, T.~E., Watts, A.~L., Bogdanov, S., {et~al.} 2019,
  \apjl, 887, L21,
  \dodoi{10.3847/2041-8213/ab481c}

\bibitem[{Riley {et~al.}(2021)Riley, Watts, Ray, Bogdanov, Guillot, Morsink,
  Bilous, Arzoumanian, Choudhury, Deneva, Gendreau, Harding, Ho, Lattimer,
  Loewenstein, Ludlam, Markwardt, Okajima, Prescod-Weinstein, Remillard, Wolff,
  Fonseca, Cromartie, Kerr, Pennucci, Parthasarathy, Ransom, Stairs, Guillemot,
  \& Cognard}]{Riley2021}
Riley, T.~E., Watts, A.~L., Ray, P.~S., {et~al.} 2021, ApJL, 918, L27, \dodoi{10.3847/2041-8213/ac0a81}


\bibitem[{Ruiz {et~al.}(2018)Ruiz, Shapiro, \& Tsokaros}]{Ruiz2018}
Ruiz, M., Shapiro, S.~L., \& Tsokaros, A. 2018, Phys. Rev. D, 97, 021501,
  \dodoi{10.1103/PhysRevD.97.021501}

\bibitem[Rutherford et~al.(2024)]{Rutherford24ApJL}
Rutherford, N., Mendes, M., Svensson, I., et al. 2024,
ApJL, 971, L19,
\dodoi{10.3847/2041-8213/ad5f02}

  \bibitem[Saes et~al.(2024)]{Saes24PRD}
Saes, J.~A., Mendes, R.~F.~P., \& Yunes, N. 2024,
Phys. Rev. D, 110, 024011,
\dodoi{10.1103/PhysRevD.110.024011}

\bibitem[Serot \& Walecka(1986)]{Serot1986}
Serot, B.~D., \& Walecka, J.~D. 1986,
Adv. Nucl. Phys., 16, 1


\bibitem[{Shi {et~al.}(2026)Shi, Cai, Li, \& Ma}]{Shi26PRD}
Shi, J.-H., Cai, B.-J., Li, B.-A., \& Ma, Y.-G. 2026,
  Phys. Rev. D, 114, 103027,
  \dodoi{10.1103/cs9n-m2qy}

\bibitem[Shibata et~al.(2017)]{Shibata17PRD}
Shibata, M., Fujibayashi, S., Hotokezaka, K., et al. 2017,
Phys. Rev. D, 96, 123012,
\dodoi{10.1103/PhysRevD.96.123012}

\bibitem[Sorensen et~al.(2024)]{Sorensen2023}
Sorensen, A., Agarwal, K., Brown, K.~W., et~al. 2024,
Prog. Part. Nucl. Phys., 134, 104080,
\dodoi{10.1016/j.ppnp.2023.104080}



\bibitem[{Tolman(1939)}]{Tolman1939}
Tolman, R.~C. 1939, Phys. Rev., 55, 364, \dodoi{10.1103/PhysRev.55.364}

\bibitem[Tsang et al.(2024)]{Tsang24NatAstro}
Tsang, C.~Y., Tsang, M.~B., Lynch, W.~G., et~al.
2024, Nature Astronomy, 8, 328,
\dodoi{10.1038/s41550-023-02161-z}

\bibitem[Typel et~al.(2015)]{Typel2015}
Typel, S., Oertel, M., \& Kl\"ahn, T. 2015,
Phys. Part. Nucl., 46, 633,
\dodoi{10.1134/S1063779615040061}


\bibitem[Xie(2026)]{Xie2026SCPMA}
Xie, W.-J. 2026,
Sci. Sin. Phys. Mech. Astron., 56, 232011,
\dodoi{10.1360/SSPMA-2025-0387}




\bibitem[{Zhang {et~al.}(2018)Zhang, Li, \& Xu}]{ZLX2018}
Zhang, N.-B., Li, B.-A., \& Xu, J. 2018, \apj, 859, 90,
  \dodoi{10.3847/1538-4357/aac027}


\bibitem[{Zhang \& Chen(2023)}]{ZC23PRC}
Zhang, Z., \& Chen, L.-W. 2023, Phys. Rev. C, 108, 024317,
  \dodoi{10.1103/PhysRevC.108.024317}





\end{thebibliography}
\end{document}